\documentclass[aps,pra,reprint,showpacs,notitlepage,superscriptaddress,twocolumn]{revtex4-2}
\usepackage{amssymb}
\usepackage{mathrsfs}
\usepackage{amsfonts}
\usepackage{graphicx}
\usepackage{amsmath}
\usepackage{dcolumn}
\usepackage{color}
\usepackage{subfigure}
\usepackage{epsfig}
\usepackage{soul}
\usepackage[colorlinks,linkcolor=blue,citecolor=blue,urlcolor=blue,hyperindex,bookmarks=false,pdfstartview=FitH]{hyperref}

\providecommand{\U}[1]{\protect\rule{.1in}{.1in}}

\newcommand{\figpanel}[2]{\hyperref[#1]{\ref*{#1}(#2)}}
\renewcommand{\eqref}[1]{\hyperref[#1]{(\ref*{#1})}}

\begin{document}

\title{Multistage switching of single-photon scattering via giant-atom coupling to a nonuniform waveguide}

\author{Jing Wang}
\thanks{These authors contributed equally to this work.}
\affiliation{School of Physics, Hainan Normal University, Haikou 571158, People’s Republic of China}

\author{Peng-Fei Wang}
\thanks{These authors contributed equally to this work.}
\affiliation{School of Physics, Hainan Normal University, Haikou 571158, People’s Republic of China}
\author{Lei Huang}
\affiliation{School of Physics, Hainan Normal University, Haikou 571158, People’s Republic of China}
\author{De-Bo Wang}
\affiliation{School of Physics, Hainan Normal University, Haikou 571158, People’s Republic of China}
\author{Jiang Zhu}
\affiliation{School of Physics, Hainan Normal University, Haikou 571158, People’s Republic of China}
\author{Han-Xiao Zhang}
\affiliation{School of Physics, Hainan Normal University, Haikou 571158, People’s Republic of China}
\author{Hong Yang}
\affiliation{School of Physics, Hainan Normal University, Haikou 571158, People’s Republic of China}

\author{Dong Yan}
\email{yand@hainnu.edu.cn}
\affiliation{School of Physics, Hainan Normal University, Haikou 571158, People’s Republic of China}

\date{\today}

\begin{abstract}
We investigate single-photon scattering from a two-level giant atom coupled at two sites to a one-dimensional coupled-resonator waveguide with nonuniform hopping. Structural asymmetry and phase-controlled interference, together with atomic decay into non-waveguide modes, enable unified control of asymmetric reflection and nonreciprocal transmission. Both scattering functionalities can reach their ideal limits under suitable conditions. Within a fixed configuration, tuning a single hopping ratio enables directional reversal and multistage switching between these functions. Segment lengths and the coupling phase independently select the reflection and transmission directions, while suitable length design enhances reflection contrast and extends the switching sequence. The key novelty is that a static nonuniform-hopping segment, rather than external driving or intrinsic chirality, provides a structural degree of freedom that cooperates with giant-atom interference to unify asymmetric reflection and nonreciprocal transmission, and to realize multistage switching within a fixed configuration. This scheme provides a theoretical route to directional single-photon transport and multifunctional control in reconfigurable quantum devices and networks.
\end{abstract}

\maketitle

\section{Introduction}
\label{section1}

Controlling the propagation direction and scattering response of single photons is essential for quantum routers and reconfigurable quantum networks~\cite{PhysRevLett.102.083601,Science.345.903,NatPhoton.3.687,Nature.453.1023}. Nonreciprocal transmission enables directional transport~\cite{NatPhoton.7.579,NatPhoton.3.91,PhysRevX.5.021025}, whereas asymmetric reflection distinguishes incidence from opposite sides and can control the balance between reflection and loss in dissipative structures~\cite{NatMater.12.108,NatPhoton.9.436,SciRep.6.35356}. Controllable switching between these complementary functions expands the capabilities of single-photon devices. Waveguide quantum electrodynamics provides a platform based on interactions between emitters and guided modes~\cite{OptLett.30.2001,RevModPhys.89.021001,RevModPhys.95.015002}. In particular, the discrete lattice and tunable interresonator hopping of coupled-resonator waveguides provide structural control of single-photon scattering~\cite{PhysRevLett.101.100501,PhysRevA.80.014301,EPJQuantumTechnol.3.10}.

Giant atoms introduce an interference mechanism by coupling to a waveguide at multiple spatially separated points. The accumulated propagation phases produce self-interference of atomic radiation, allowing decay rates, frequency shifts, and coherence properties to be engineered through the coupling geometry and phases~\cite{fiveyear,gustafsson2014propagating,LambAFK}. This nonlocal coupling supports decoherence-free interactions~\cite{braidedkannan2020waveguide,NoriGA,FCdeco,complexDFI,PhysRevA.105.023712,PhysRevA.107.013710,PhysRevResearch.6.043222,leonforte2024quantum}, chiral emission~\cite{PhysRevX.13.021039,chen2022giant,du2022giant,wang2022chiral,wang2024unconventional,wang2026nonlinear,crzs-k718,10.1002/qute.70469}, non-Markovian delay effects~\cite{andersson2019non,guo2017giant,du2022giantPRR,xu2024catch,PhysRevA.109.023712}, and unconventional bound states~\cite{PhysRevA.107.023716,WXchiral1,oscillating1}. Giant atoms have been experimentally realized in superconducting circuits coupled to surface acoustic waves~\cite{gustafsson2014propagating,andersson2019non} or microwave transmission lines~\cite{braidedkannan2020waveguide,PhysRevX.13.021039,vadiraj2021engineering}. Theoretical implementation schemes have also been proposed using optical lattices~\cite{gonzalez2019engineering}, coupled waveguide arrays~\cite{longhi2020photonic,PhysRevA.107.023716}, Rydberg atoms~\cite{chen2023giant,chen2024giant,cc46-f919}, topological cold-atom systems~\cite{z8yz-rq26}, synthetic photonic dimensions~\cite{du2022giant,xiao2022bound}, and spin ensembles~\cite{wang2022giant}. Previous single-photon studies have employed coupling phases, chiral coupling, and external driving to realize nonreciprocal transmission and directional routing~\cite{chen2022giant,PhysRevA.109.063703,CommunTheorPhys.76.115501,CommunTheorPhys.75.035103}. They have also clarified how atomic dissipation and propagation delay affect scattering directionality and spectral structure~\cite{chen2022giant,CommunTheorPhys.75.035103,PhysRevA.104.033710}. Combining this interference with structural control of local fields in discrete waveguides provides a route to unified control of reflection and transmission.

Here, we examine how waveguide inhomogeneity and giant-atom interference cooperate to control directional single-photon scattering. A two-level giant atom couples at two sites to a coupled-resonator waveguide containing a finite segment of tunable hopping. Structural inversion asymmetry produces different standing-wave conditions at the coupling sites, while phase-induced time-reversal symmetry breaking makes the effective atomic drive direction dependent. We derive the conditions under which these mechanisms, together with atomic decay into non-waveguide modes, yield perfectly asymmetric reflection or perfect nonreciprocal transmission. The hopping ratio $\mathcal{I}=J/\xi$ controls the effective waveguide boundaries and enables switching between the corresponding scattering regimes. Suitable atom--resonator detuning and geometry extend this control to multistage sequences within a fixed configuration. The side-segment lengths and coupling phase select the reflection and transmission directions, respectively. We further relate the improved limiting reflection contrast and additional transmission windows with alternating direction to the length dependence of waveguide feedback and the discrete modes of the central segment.

The remainder of this paper is organized as follows. Section~\ref{section2} presents the model and scattering theory. Section~\ref{section3} analyzes the formation and directional control of asymmetric reflection. Section~\ref{section4} discusses switching between asymmetric reflection and nonreciprocal transmission. Section~\ref{section5} examines multistage switching and the effects of segment lengths. Section~\ref{section6} concludes the paper.
\section{Model and scattering theory}
\label{section2}

\begin{figure}[htbp]
    \centering
    \includegraphics[width=1\linewidth]{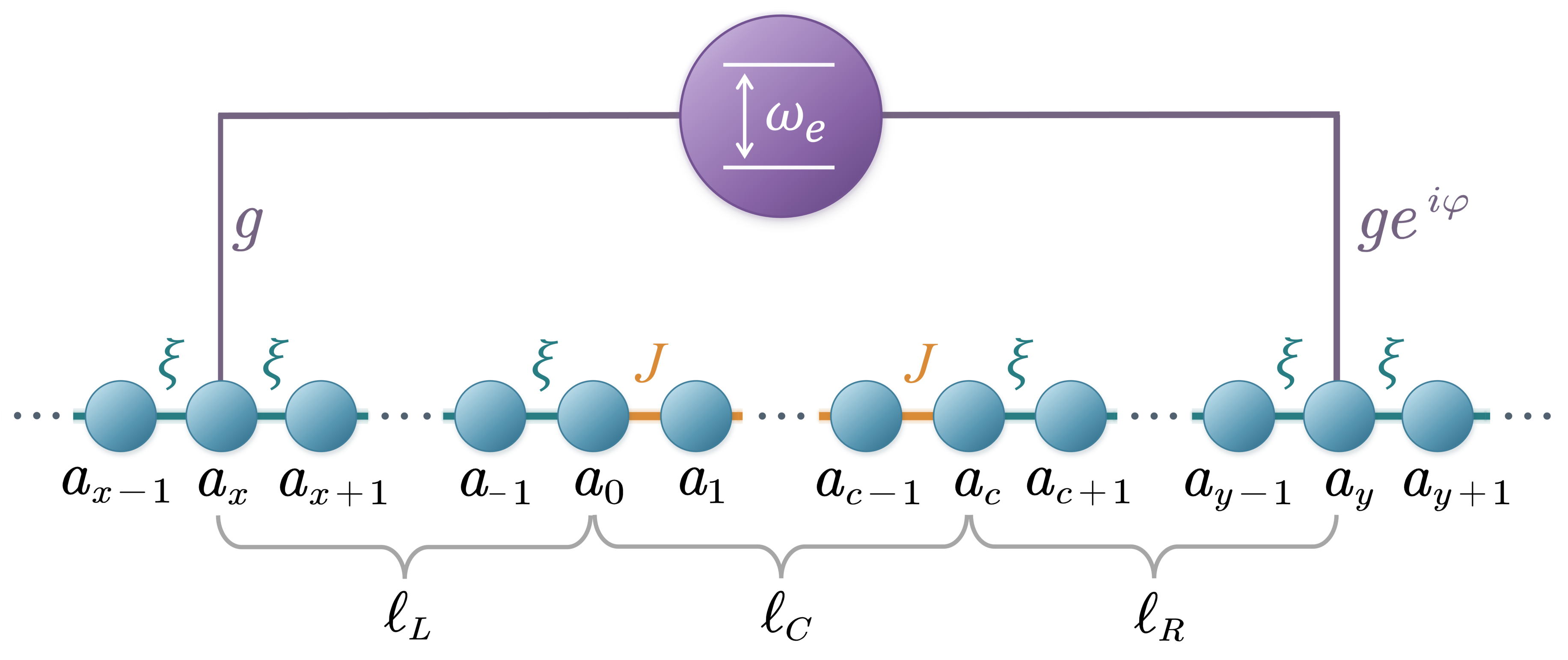}
     \caption{Schematic of a two-level giant atom coupled to a one-dimensional coupled-resonator waveguide with nonuniform hopping. The central region contains resonators $0,1,\ldots,c$ (i.e., $c+1$ sites and $c$ bonds of strength $J$), while the hopping strength on all remaining bonds is $\xi$. The giant atom has transition frequency $\omega_e$ and couples to the $x$th and $y$th resonators with coupling strength $g$ at each site and an additional relative coupling phase $\varphi$. The interfaces at $0$ and $c$ divide the waveguide between the two coupling sites into three finite uniform segments of lengths $\ell_L=-x$, $\ell_C=c$, and $\ell_R=y-c$, measured in units of the lattice spacing.}
    \label{FIG1}
\end{figure}
As schematically shown in Fig.~\ref{FIG1}, we consider a two-level giant atom coupled to an infinitely long one-dimensional coupled-resonator waveguide. All resonators have the same resonance frequency $\omega_c$, whereas the photon hopping strength between adjacent resonators is $J$ for $0\leqslant j<c$ and $\xi$ elsewhere. Spatially nonuniform hopping has been experimentally realized by engineering the spacing between neighboring superconducting resonators~\cite{PhysRevX.11.011015}. Theoretical circuit designs based on Cooper-pair boxes or superconducting quantum interference devices offer a possible route to tuning $J$ while keeping $\xi$ fixed~\cite{PhysRevA.80.014301,PhysRevB.87.134504}. The waveguide Hamiltonian reads ($\hbar=1$ in this paper)
\begin{equation}
\begin{aligned}
H_{\mathrm{wg}}
={}&\omega_c\sum_{j=-\infty}^{+\infty}a_j^\dagger a_j
-J\sum_{j=0}^{c-1}
\left(a_{j+1}^\dagger a_j+\mathrm{H.c.}\right)\\
&-\xi\left[\left(
\sum_{j=-\infty}^{-1}a_{j+1}^\dagger a_j
+\sum_{j=c}^{+\infty}a_{j+1}^\dagger a_j\right)
+\mathrm{H.c.}
\right].
\end{aligned}
\label{EQ1}
\end{equation}
Here, $a_j^\dagger$ and $a_j$ are the photon creation and annihilation operators for the $j$th resonator, respectively, and $\mathrm{H.c.}$ denotes the Hermitian conjugate. 

The effective atomic Hamiltonian is
\begin{equation}
H_e=
\left(\omega_e-i\frac{\gamma_e}{2}\right)|e\rangle \langle e|.
\label{EQ2}
\end{equation}
Here, $|g\rangle$ and $|e\rangle$ are the atomic ground and excited states, respectively, $\omega_e$ is the transition frequency, and $\gamma_e$ is the decay rate of the excited-state population into non-waveguide modes. 

The giant atom interacts with the waveguide by coupling to the $x$th and $y$th resonators, with $x<0<c<y$. Both atom--resonator coupling strengths are $g$, and an additional relative coupling phase $\varphi$ is introduced between the two coupling paths~\cite{PhysRevX.13.021039}. Within the rotating-wave approximation, the interaction Hamiltonian is
\begin{equation}
\begin{aligned}
H_\mathrm{I}
={}&g\left(a_x^\dagger+e^{i\varphi}a_y^\dagger\right)\sigma_-+\mathrm{H.c.}
\end{aligned}
\label{EQ3}
\end{equation}
The atomic raising and lowering operators are $\sigma_+=|e\rangle\langle g|$ and $\sigma_-=|g\rangle\langle e|$, respectively. For nonzero inter-resonator coupling and $\varphi\neq n\pi$ with $n\in\mathbb{Z}$, the coupling phase breaks the time-reversal symmetry of the coherent Hamiltonian. The total effective Hamiltonian is therefore $H=H_{\mathrm{wg}}+H_e+H_{\mathrm{I}}$.

In the single-excitation subspace, a stationary scattering state
with energy $E$ can be written as
\begin{equation}
|\psi_E\rangle
=
\sum_{j=-\infty}^{+\infty}
u_j a_j^\dagger|0,g\rangle
+u_e|0,e\rangle.
\label{EQ4}
\end{equation}
Here, $u_j$ is the probability amplitude for a photon in the $j$th
resonator with the atom in its ground state, and $u_e$ is the
probability amplitude for the excited atom with the waveguide in
vacuum. The state $|0\rangle$ denotes the photon vacuum of the waveguide.

Projecting the stationary Schr\"odinger equation $H|\psi_E\rangle=E|\psi_E\rangle$ onto the atomic excited state and the single-photon states of the resonators yields
\begin{equation}
\begin{aligned}
&\left(\Delta+\frac{i\gamma_e}{2}\right)u_e
=g u_x+g e^{-i\varphi}u_y,\\[2mm]
&(E-\omega_c)u_j
=-h_{j-1}u_{j-1}-h_j u_{j+1}
+g u_e\!(\delta_{j,x}+e^{i\varphi}\delta_{j,y}).
\end{aligned}
\label{EQ5}
\end{equation}
Here, $\Delta=E-\omega_e$ is the detuning of the incident photon from the atomic transition, and $\delta_{j,m}$ is the Kronecker delta. The hopping strength $h_j$ between the $j$th and $(j+1)$th resonators equals $J$ for $0\leqslant j<c$ and $\xi$ elsewhere. At the two interfaces $j=0,c$ and the atom--waveguide coupling sites $j=x,y$, Eq.~\eqref{EQ5} gives the matching conditions
\begin{equation}
\begin{aligned}
&(E-\omega_c)u_0+\xi u_{-1}+J u_1=0,\\
&(E-\omega_c)u_c+J u_{c-1}+\xi u_{c+1}=0,\\
&(E-\omega_c)u_x+\xi u_{x-1}+\xi u_{x+1}-g u_e=0,\\
&(E-\omega_c)u_y+\xi u_{y-1}+\xi u_{y+1}
-g e^{i\varphi}u_e=0,\\
&g u_x+g e^{-i\varphi}u_y
-\left(\Delta+\frac{i\gamma_e}{2}\right)u_e=0.
\end{aligned}
\label{EQ6}
\end{equation}
These conditions match the resonator excitation amplitudes at the interfaces and relate the amplitudes at $j=x,y$ to the atomic excitation amplitude.

The incident photon has energy $E=\omega_c-2\xi\cos k$. For propagating states, we choose $0<k<\pi$, giving a positive group velocity $v_k=2\xi\sin k$. Energy conservation in stationary scattering requires the wave numbers $k$ and $q$ in the outer and central regions to satisfy $\cos k=(\omega_c-E)/(2\xi)$ and $\cos q=(\omega_c-E)/(2J)$, respectively. For propagating incidence one also requires $|E-\omega_c|\le 2\xi$. When $|E-\omega_c|>2J$, the incident energy lies outside the central-region band, and $q$ becomes complex, yielding evanescent solutions. Since the central region is finite, both independent spatial solutions must be retained to satisfy the matching conditions at its two ends.

To eliminate the internal resonator excitation amplitudes in the three finite uniform segments, we express the amplitude at each site in terms of the two endpoint amplitudes. The uniform-region difference equations and endpoint conditions give
\begin{equation}
u_j=
\begin{cases}
\displaystyle
\frac{\sin(-jk)}{\sin(\ell_L k)}u_x
+\frac{\sin[(j-x)k]}{\sin(\ell_L k)}u_0,
&x\leqslant j\leqslant0,\\[3mm]
\displaystyle
\frac{\sin[(\ell_C-j)q]}{\sin(\ell_C q)}u_0
+\frac{\sin(jq)}{\sin(\ell_C q)}u_c,
&0\leqslant j\leqslant c,\\[3mm]
\displaystyle
\frac{\sin[(y-j)k]}{\sin(\ell_R k)}u_c
+\frac{\sin[(j-c)k]}{\sin(\ell_R k)}u_y,
&c\leqslant j\leqslant y.
\end{cases}
\label{EQ7}
\end{equation}
Here, $\ell_L=-x$, $\ell_C=c$, and $\ell_R=y-c$ are the lengths of the left, central, and right segments in units of the lattice spacing.

To treat incidence from either side in a unified form, we write the resonator excitation amplitudes in the two external leads as
\begin{equation}
u_j=
\begin{cases}
\eta_L e^{ikj}+\varepsilon_L e^{-ikj}, & j\leqslant x,\\
\eta_R e^{-ikj}+\varepsilon_R e^{ikj}, & j\geqslant y.
\end{cases}
\label{EQ8}
\end{equation}
Here, $\eta_L$ and $\eta_R$ are the incident amplitudes from the left and right, respectively, while $\varepsilon_L$ and $\varepsilon_R$ are the outgoing amplitudes into the corresponding leads. Matching Eqs.~\eqref{EQ7} and \eqref{EQ8} at $j=x,y$ eliminates $\varepsilon_L$ and $\varepsilon_R$ and yields
\begin{equation}
\begin{aligned}
u_{x-1}
&=e^{ik}u_x-2i\sin k\,\eta_L e^{ikx},\\
u_{y+1}
&=e^{ik}u_y-2i\sin k\,\eta_R e^{-iky}.
\end{aligned}
\label{EQ9}
\end{equation}

Substituting the neighboring-site amplitudes from Eq.~\eqref{EQ7} and the lead amplitudes from Eq.~\eqref{EQ9} into Eq.~\eqref{EQ6} yields the following reduced linear system
\begin{equation}
\begin{aligned}
&(\alpha_L-\alpha_C)u_0-\beta_Lu_x-\beta_Cu_c=0,\\
&(\alpha_R-\alpha_C)u_c-\beta_Ru_y-\beta_Cu_0=0,\\
&\kappa_Lu_x-\beta_Lu_0+g u_e-S_L=0,\\
&\kappa_Ru_y-\beta_Ru_c+g e^{i\varphi}u_e-S_R=0,\\
&g u_x+g e^{-i\varphi}u_y
-\left(\Delta+i\dfrac{\gamma_e}{2}\right)u_e=0.
\end{aligned}
\label{EQ10}
\end{equation}
The coefficients resulting from the elimination are
\begin{equation}
\begin{aligned}
\beta_L&=\xi\frac{\sin k}{\sin(\ell_L k)},
&
\alpha_L&=\xi\frac{\sin[(\ell_L+1)k]}{\sin(\ell_L k)},\\[2mm]
\beta_C&=J\frac{\sin q}{\sin(\ell_C q)},
&
\alpha_C&=J\frac{\sin[(\ell_C-1)q]}{\sin(\ell_C q)},\\[2mm]
\beta_R&=\xi\frac{\sin k}{\sin(\ell_R k)},
&
\alpha_R&=\xi\frac{\sin[(\ell_R+1)k]}{\sin(\ell_R k)}.
\end{aligned}
\label{EQ11}
\end{equation}
Note that the expressions in Eqs.~(7) and (11) are understood by continuity when any of $\sin(\ell_L k)=0$, $\sin(\ell_C q)=0$, or $\sin(\ell_R k)=0$; in that case the corresponding endpoint amplitudes are not independent and the endpoint constraint is used instead.
Here, $\beta_L$, $\beta_C$, and $\beta_R$ are the energy-dependent effective hopping coefficients between the endpoints of the left, central, and right segments, respectively. The diagonal coefficients $\alpha_L$ and $\alpha_R$ incorporate the outer-region dispersion and the elimination of the internal amplitudes in the side segments, while $\alpha_C$ is the diagonal correction from the central segment. The endpoint coefficients at the atomic coupling sites are $\kappa_L=\beta_L e^{-ik\ell_L}$ and $\kappa_R=\beta_R e^{-ik\ell_R}$. The incident source terms are $S_L=-iv_k\eta_L e^{ikx}$ and $S_R=-iv_k\eta_R e^{-iky}$.

For a photon incident from the left, $(\eta_L,\eta_R)=(1,0)$ and $(\varepsilon_L,\varepsilon_R)=(r_L,t_L)$. For a photon incident from the right, $(\eta_L,\eta_R)=(0,1)$ and $(\varepsilon_L,\varepsilon_R)=(t_R,r_R)$. Since the two external leads have identical dispersion relations and group velocities, the transmittance and reflectance are $T_\nu=|t_\nu|^2$ and $R_\nu=|r_\nu|^2$, respectively, where $\nu=L,R$. Solving Eq.~\eqref{EQ10} with the scattering boundary conditions in Eq.~\eqref{EQ8} gives
\begin{equation}
\begin{aligned}
T_L&=v_k^2
\left|
\frac{
\Lambda\left(\Delta+i\frac{\gamma_e}{2}\right)
+g^2e^{i\varphi}
}{
\mathcal B\left(\Delta+i\frac{\gamma_e}{2}\right)
+g^2\mathcal S_{\varphi}
}
\right|^2,\\[2mm]
T_R&=v_k^2
\left|
\frac{
\Lambda\left(\Delta+i\frac{\gamma_e}{2}\right)
+g^2e^{-i\varphi}
}{
\mathcal B\left(\Delta+i\frac{\gamma_e}{2}\right)
+g^2\mathcal S_{\varphi}
}
\right|^2,\\[2mm]
R_L&=
\left|
\frac{
(\mathcal B+iv_kp_R)
\left(\Delta+i\frac{\gamma_e}{2}\right)
+g^2(\mathcal S_{\varphi}+iv_k)
}{
\mathcal B\left(\Delta+i\frac{\gamma_e}{2}\right)
+g^2\mathcal S_{\varphi}
}
\right|^2,\\[2mm]
R_R&=
\left|
\frac{
(\mathcal B+iv_kp_L)
\left(\Delta+i\frac{\gamma_e}{2}\right)
+g^2(\mathcal S_{\varphi}+iv_k)
}{
\mathcal B\left(\Delta+i\frac{\gamma_e}{2}\right)
+g^2\mathcal S_{\varphi}
}
\right|^2.
\end{aligned}
\label{EQ12}
\end{equation}
Here, $\Lambda$, $p_L$, and $p_R$ are the effective coefficients obtained by further eliminating the resonator excitation amplitudes $u_0$ and $u_c$ at the two interfaces. Their expressions are
\begin{equation}
\begin{aligned}
&\Lambda=-
\frac{\beta_L\beta_C\beta_R}
{(\alpha_L-\alpha_C)(\alpha_R-\alpha_C)-\beta_C^2},\\[2mm]
&p_L=\kappa_L-
\frac{(\alpha_R-\alpha_C)\beta_L^2}
{(\alpha_L-\alpha_C)(\alpha_R-\alpha_C)-\beta_C^2},\\[2mm]
&p_R=\kappa_R-
\frac{(\alpha_L-\alpha_C)\beta_R^2}
{(\alpha_L-\alpha_C)(\alpha_R-\alpha_C)-\beta_C^2}.
\end{aligned}
\label{EQ13}
\end{equation}
For compactness, we define $\mathcal B=p_Lp_R-\Lambda^2$ and $\mathcal S_{\varphi}=p_L+p_R-2\Lambda\cos\varphi$.

To analyze photon loss into non-waveguide modes in different scattering states, the interface excitation amplitudes $u_0$ and $u_c$ are eliminated using the first two equations in Eq.~\eqref{EQ10}. The third and fourth equations then reduce to
\begin{equation}
\begin{aligned}
&p_Lu_x+\Lambda u_y+g u_e-S_L=0,\\
&\Lambda u_x+p_Ru_y+g e^{i\varphi}u_e-S_R=0.
\end{aligned}
\label{EQ14}
\end{equation}
Eliminating $u_x$ and $u_y$ and substituting into the last equation in Eq.~\eqref{EQ10} yields the atomic response equation
\begin{equation}
\left(
\Delta+i\frac{\gamma_e}{2}
+\frac{g^2\mathcal S_{\varphi}}{\mathcal B}
\right)u_e
=\mathcal G_L\eta_L+\mathcal G_R\eta_R,
\label{EQ15}
\end{equation}
where the effective drive coefficients for unit-amplitude incidence from the left and right are
\begin{equation}
\begin{aligned}
\mathcal G_L
&=-\frac{iv_kg\,e^{ikx}}{\mathcal B}
\left(p_R-\Lambda e^{-i\varphi}\right),\\[2mm]
\mathcal G_R
&=-\frac{iv_kg\,e^{-iky}}{\mathcal B}
\left(p_Le^{-i\varphi}-\Lambda\right).
\end{aligned}
\label{EQ16}
\end{equation}
The right-hand side of Eq.~\eqref{EQ15} describes the effective atomic drive, with $\mathcal G_L$ and $\mathcal G_R$ incorporating the waveguide structure and coupling phase. On the left-hand side, $(\Delta+i\gamma_e/2)u_e$ accounts for photon--atom detuning and atomic decay into non-waveguide modes. The feedback arising from the eliminated waveguide amplitudes is described by the self-energy $\Sigma_{\mathrm{wg}}=-g^2\mathcal S_{\varphi}/\mathcal B$, where $\delta\omega=\operatorname{Re}\Sigma_{\mathrm{wg}}$ is the waveguide-induced atomic frequency shift and $\Gamma_{\mathrm{wg}}=-2\operatorname{Im}\Sigma_{\mathrm{wg}}$ is the effective waveguide radiative decay rate. For unit-amplitude incidence from one side, the atomic excitation amplitude is therefore
\begin{equation}
u_e^{(\nu)}
=
\frac{\mathcal G_\nu}
{\Delta-\delta\omega+
i(\gamma_e+\Gamma_{\mathrm{wg}})/2},
\qquad \nu=L,R.
\label{EQ17}
\end{equation}

The direction-resolved input coupling rates are defined as $\Gamma_\nu=|\mathcal G_\nu|^2/v_k$. Since atomic decay into non-waveguide modes is the only loss mechanism, the non-waveguide loss probability $A_\nu=\gamma_e|u_e^{(\nu)}|^2/v_k$ is given by
\begin{equation}
A_\nu=
\frac{4\gamma_e\Gamma_\nu}
{4(\Delta-\delta\omega)^2+
(\gamma_e+\Gamma_{\mathrm{wg}})^2},
\qquad \nu=L,R.
\label{EQ18}
\end{equation}
Complete photon loss for incidence from side $\nu$ thus requires $\Delta=\delta\omega$ and $4\gamma_e\Gamma_\nu=(\gamma_e+\Gamma_{\mathrm{wg}})^2$. The first condition compensates the waveguide-induced frequency shift. If the atom is decoupled from the opposite incidence direction, $\Gamma_{\mathrm{wg}}=\Gamma_\nu$, the second condition reduces to $\gamma_e=\Gamma_{\mathrm{wg}}=\Gamma_\nu$.

\section{Formation and directional switching of asymmetric reflection}
\label{section3}

\begin{figure}[htbp]
    \centering
    \includegraphics[width=1\linewidth]{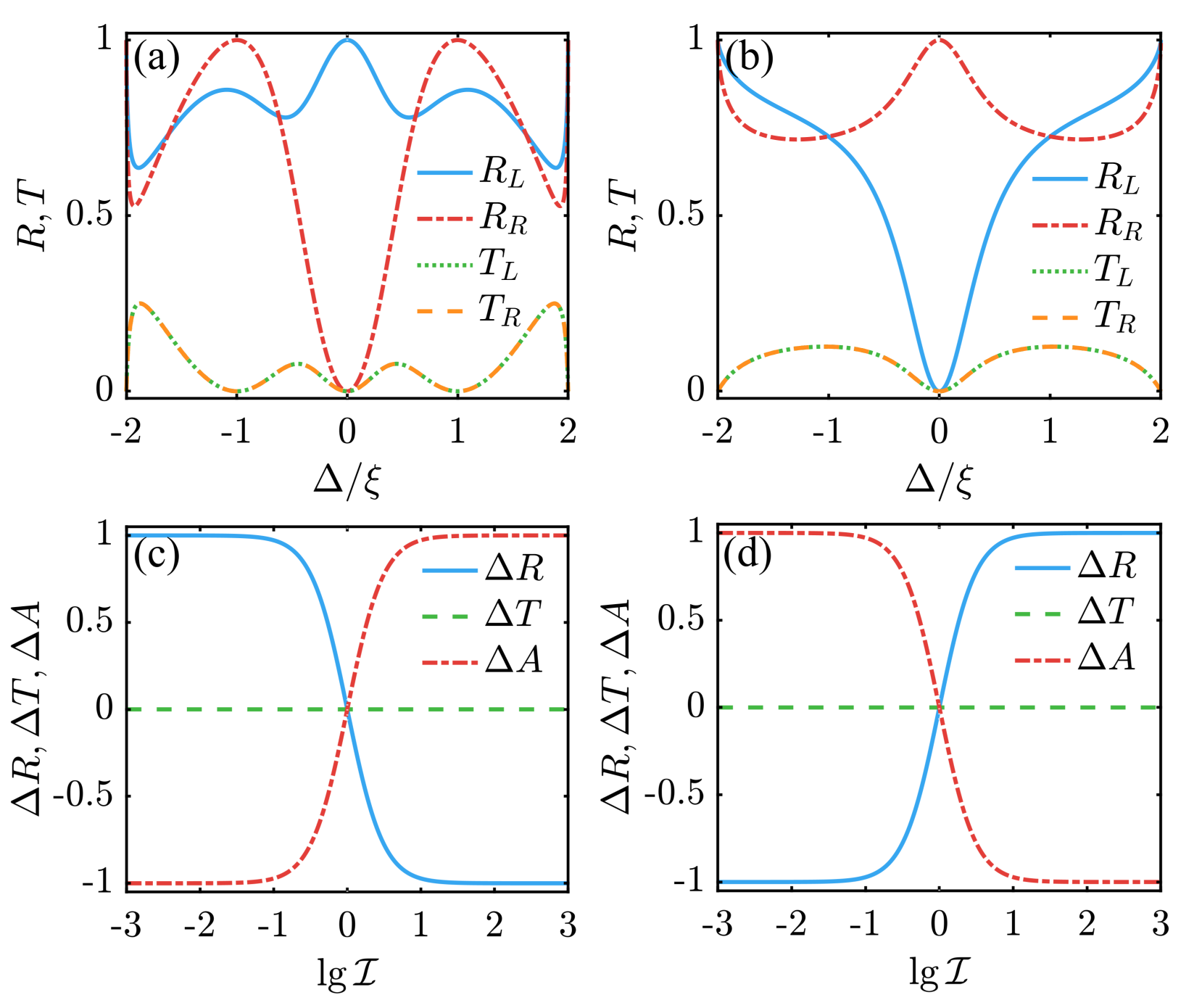}
     \caption{(a), (b) Reflectances $R_L$ and $R_R$ and transmittances $T_L$ and $T_R$ as functions of the normalized detuning $\Delta/\xi$ for $\mathcal{I}=0$ and $\mathcal{I}\to\infty$, respectively. (c), (d) Differences in reflectance $\Delta R=R_L-R_R$, transmittance $\Delta T=T_L-T_R$, and non-waveguide loss probability $\Delta A=A_L-A_R$ as functions of $\lg\mathcal{I}$ at resonance, $\Delta=0$. The segment lengths are $(\ell_L,\ell_C,\ell_R)=(1,1,2)$ in (a)--(c) and $(2,1,1)$ in (d). Other parameters are $\omega_e=\omega_c$, $g=\xi/2$, $\gamma_e=2g^2/\xi$, and $\varphi=0$. The limits $\lg\mathcal{I}\to-\infty$ and $\lg\mathcal{I}\to+\infty$ correspond to $\mathcal{I}\to0$ and $\mathcal{I}\to\infty$, respectively.}
    \label{FIG2}
\end{figure}

In this section, we examine the effect of spatial inversion symmetry breaking on scattering. The coupling phase is set to $\varphi=0$ to exclude phase-induced time-reversal symmetry breaking. A configuration with segment lengths $(\ell_L,\ell_C,\ell_R)=(1,1,2)$ is considered, and the atomic frequency is set to $\omega_e=\omega_c$. At resonance, $\Delta=0$, giving $k=\pi/2$. For $\ell_R=2$ and $k=\pi/2$, $\sin(\ell_R k)=\sin(\pi)=0$; Eq.~(12) is understood as the limit $k\to\pi/2$ (equivalently, using the endpoint constraint $u_y=-u_c$). For $\mathcal{I}=0$ and $\mathcal{I}\to\infty$, the corresponding $J\to0$ and $J\to\infty$ limits of the central-segment coefficients in Eq.~(11) are used. For a photon incident from the left, substituting these conditions into Eq.~\eqref{EQ12} and defining the hopping ratio $\mathcal{I}=J/\xi$ simplifies $R_L$ and $T_L$ to
\begin{equation}
\begin{aligned}
R_L&=
\left|
\frac{\xi\gamma_e(1-\mathcal{I}^2)+2g^2(1+\mathcal{I})^2}
{\xi\gamma_e(1+\mathcal{I}^2)+2g^2(1+\mathcal{I})^2}
\right|^2,\\[2mm]
T_L&=
\left|
\frac{2\xi\gamma_e\mathcal{I}}
{\xi\gamma_e(1+\mathcal{I}^2)+2g^2(1+\mathcal{I})^2}
\right|^2.
\end{aligned}
\label{EQ19}
\end{equation}
At $\mathcal{I}=0$, resonator $0$ becomes the terminal resonator of the left waveguide. At resonance, its lattice equation $(E-\omega_c)u_0^{(L)}=-\xi u_{-1}^{(L)}-Ju_1^{(L)}$ gives $u_{-1}^{(L)}=0$, placing the left atomic coupling site at a standing-wave node. For a photon incident from the left with unit incident amplitude, the boundary condition gives $u_{-1}^{(L)}=i(r_L-1)$. Destructive interference between the incident and reflected waves at this coupling site suppresses atomic excitation, causing both transmission and loss to vanish, with $T_L=0$ and $A_L=0$. This node-induced suppression explains the perfect-reflection limit of Eq.~\eqref{EQ19}, consistent with Fig.~\figpanel{FIG2}{a}. Meanwhile, perfect reflection coexists with a finite amplitude $u_0^{(L)}=2$ at the terminal resonator and a vanishing net field at the atomic coupling site.

For a photon incident from the right, the left atomic coupling site $x=-1$ still satisfies $u_{-1}^{(R)}=0$ when $\mathcal{I}=0$. The transmitted-wave boundary condition $u_{-1}^{(R)}=it_R$ therefore gives $T_R=0$. At resonance, the amplitudes satisfy $u_1^{(R)}=-u_3^{(R)}$ and $u_2^{(R)}=0$, establishing a node at resonator $2$. The amplitudes at resonators $3$ and $4$ satisfy $u_3^{(R)}=i(1-r_R)$ and $u_4^{(R)}=1+r_R$, respectively. Since $u_2^{(R)}=0$, the amplitude equation at resonator $3$ reduces to $\xi u_4^{(R)}=g u_e^{(R)}$, giving $u_3^{(R)}=2i-i(g/\xi)u_e^{(R)}$. Here, $2i$ is the background standing-wave field formed by the incident wave and reflection from the truncated waveguide, while $-i(g/\xi)u_e^{(R)}$ is the field radiated by the atom into the waveguide. The atomic coupling site at resonator $3$ thus lies at an antinode of the background standing wave, allowing the incident photon to drive the atom efficiently. Substituting $u_3^{(R)}$ into the atomic equation $i(\gamma_e/2)u_e^{(R)}=g u_3^{(R)}$ gives $u_e^{(R)}=4g/(\gamma_e+\Gamma_{\mathrm{wg}})$, where $\Gamma_{\mathrm{wg}}=2g^2/\xi$ is the effective waveguide radiative decay rate at resonance.

Since $\Delta=\delta\omega=0$ and $\Gamma_R=\Gamma_{\mathrm{wg}}$, Eq.~\eqref{EQ18} gives the non-waveguide loss probability for right incidence
\begin{equation}
A_R=
\frac{4\gamma_e\Gamma_{\mathrm{wg}}}
{(\gamma_e+\Gamma_{\mathrm{wg}})^2}.
\label{EQ20}
\end{equation}
The loss probability reaches $1$ only when $\gamma_e=\Gamma_{\mathrm{wg}}$, so complete photon loss requires the dissipation-matching condition $\gamma_e=2g^2/\xi$. Under this matching condition, Eq.~\eqref{EQ12} gives the reflectance and transmittance for right incidence as functions of $\mathcal{I}$,
\begin{equation}
R_R=\frac{\mathcal{I}^2(1+\mathcal{I})^2}{(1+\mathcal{I}+\mathcal{I}^2)^2},
\qquad
T_R=\frac{\mathcal{I}^2}{(1+\mathcal{I}+\mathcal{I}^2)^2}.
\label{EQ21}
\end{equation}
At $\mathcal{I}=0$, $R_R=T_R=0$ and $A_R=1$, so the entire incident flux leaves the system through atomic decay into non-waveguide modes, as shown in Fig.~\figpanel{FIG2}{a}. Together with perfect reflection for left incidence, this yields perfectly asymmetric reflection, approached in the small-$\mathcal{I}$ limit in Fig.~\figpanel{FIG2}{c}.

As $\mathcal{I}\to\infty$, resonators $0$ and $1$ form a dimer with two hybridized modes at frequencies $\omega_c\pm J$. Their detunings from the fixed incident energy $E=\omega_c$ increase with $J$. For a resonant photon incident from the right, the lattice equations at these resonators give $u_1^{(R)}=-u_{-1}^{(R)}/\mathcal{I}$ and $u_0^{(R)}=-u_2^{(R)}/\mathcal{I}$, while the equation at resonator $2$ requires $u_3^{(R)}=-u_1^{(R)}=u_{-1}^{(R)}/\mathcal{I}$. Since the external scattering amplitudes remain bounded, $u_3^{(R)}=0$, indicating a node at the atomic coupling site on resonator $3$. The right-incidence boundary condition $u_3^{(R)}=i(1-r_R)$ then gives $R_R=1$. Flux conservation further implies $T_R=0$ and $A_R=0$.

For a resonant photon incident from the left, this limit gives $u_{-1}^{(L)}=-2i-i(g/\xi)u_e^{(L)}$, where the background term $-2i$ corresponds to an antinode of the standing wave in the truncated left waveguide. Compared with the $\mathcal{I}=0$ limit, the node at the atomic coupling sites shifts from resonator $-1$ to resonator $3$, while the background standing-wave antinode shifts from resonator $3$ to resonator $-1$. Here, $A_L$ has the same expression as Eq.~\eqref{EQ20}. Under the same dissipation-matching condition $\gamma_e=2g^2/\xi$, left incidence gives $R_L=0$, $T_L=0$, and $A_L=1$. The system therefore exhibits perfectly asymmetric reflection with the direction reversed relative to the $\mathcal{I}=0$ case. A nearly perfect realization is shown in Fig.~\figpanel{FIG2}{b}. Continuous tuning of $\mathcal{I}$ switches the direction of the reflection asymmetry between these two limits. Figure~\figpanel{FIG2}{c} shows the continuous evolution of the differences in reflectance and non-waveguide loss probability during this switching process.

Next, the left and right segment lengths are interchanged, changing $(\ell_L,\ell_C,\ell_R)$ from $(1,1,2)$ to $(2,1,1)$ while keeping all other parameters unchanged. This configuration is the mirror image of the previous one, interchanging the node and background-antinode roles of the two atomic coupling sites and reversing the scattering responses for left and right incidence. At $\mathcal{I}=0$, left incidence gives complete photon loss, whereas right incidence gives perfect reflection. As $\mathcal{I}\to\infty$, the system approaches perfect reflection for left incidence and complete photon loss for right incidence. Accordingly, Fig.~\figpanel{FIG2}{d} shows $\Delta R=R_L-R_R$ evolving from $-1$ to $1$ and $\Delta A=A_L-A_R$ from $1$ to $-1$ as $\mathcal{I}$ increases, reversing the switching direction in Fig.~\figpanel{FIG2}{c}. Thus, the arrangement of the side-segment lengths $(\ell_L,\ell_R)$ determines the switching direction, while the hopping ratio $\mathcal{I}$ continuously tunes between the two oppositely directed asymmetric-reflection states.

\section{Multiple switching pathways between nonreciprocal transmission and asymmetric reflection}
\label{section4}

In this section, we introduce a nontrivial coupling phase to break the time-reversal symmetry of the coherent Hamiltonian and examine its interplay with spatial inversion symmetry breaking in single-photon scattering. The coupling phase is first set to $\varphi=\pi/2$, and the segment lengths are chosen as $(\ell_L,\ell_C,\ell_R)=(1,2,2)$. At $\mathcal{I}=1$, $J=\xi$ and the waveguide becomes uniform. For unit-amplitude incidence from the left and right, the effective drive coefficients in Eq.~\eqref{EQ16} reduce to
\begin{equation}
\begin{aligned}
\mathcal G_L&=g\left(e^{-ik}-ie^{4ik}\right),\\
\mathcal G_R&=g\left(e^{ik}-ie^{-4ik}\right).
\end{aligned}
\label{EQ22}
\end{equation}
The resonance condition $\Delta=0$ is again considered, giving $k=\pi/2$. For a photon incident from the right, the drive contributions at the two coupling sites are $ig$ and $-ig$, which cancel exactly, giving $\mathcal G_R=0$. Since the total effective atomic drive vanishes, Eq.~\eqref{EQ17} gives $u_e^{(R)}=0$. Consequently, neither waveguide emission nor atomic decay into non-waveguide modes occurs. Since the uniform waveguide produces no reflection, the incident photon propagates directly through it, with $R_R=0$, $T_R=1$, and $A_R=0$.

\begin{figure}[htbp]
    \centering
    \includegraphics[width=1\linewidth]{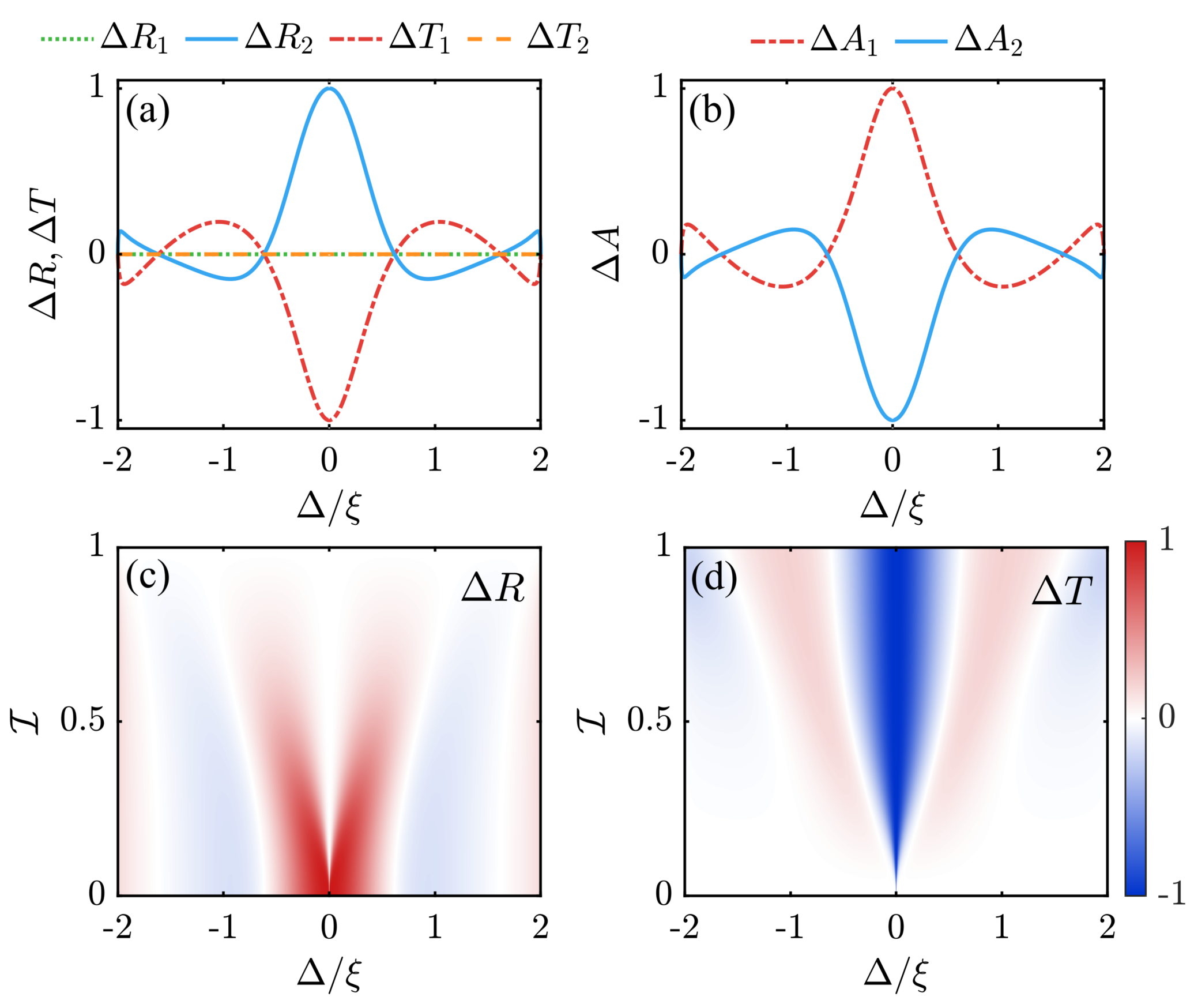}
    \caption{(a) Differences in reflectance $\Delta R=R_L-R_R$ and transmittance $\Delta T=T_L-T_R$ as functions of the normalized detuning $\Delta/\xi$. (b) Difference in non-waveguide loss probability $\Delta A=A_L-A_R$ as a function of $\Delta/\xi$. In (a) and (b), subscripts $1$ and $2$ correspond to $\mathcal{I}=1$ and $\mathcal{I}=0$, respectively. (c), (d) $\Delta R$ and $\Delta T$, respectively, as functions of $\Delta/\xi$ and the hopping ratio $\mathcal{I}=J/\xi$. The segment lengths are $(\ell_L,\ell_C,\ell_R)=(1,2,2)$. Other parameters are $\omega_e=\omega_c$, $g=\xi/2$, $\gamma_e=2g^2/\xi$, and $\varphi=\pi/2$.}
    \label{FIG3}
\end{figure}

For a photon incident from the left, Eq.~\eqref{EQ22} gives $\mathcal G_L=-2ig$, indicating constructive interference between the two drive contributions. For the present parameters, $\delta\omega=0$ and $\Gamma_L=\Gamma_{\mathrm{wg}}=2g^2/\xi$. Substitution into Eq.~\eqref{EQ17} yields $u_e^{(L)}=-4g/(\gamma_e+\Gamma_{\mathrm{wg}})$. Equation~\eqref{EQ18} then gives $A_L=4\gamma_e\Gamma_{\mathrm{wg}}/(\gamma_e+\Gamma_{\mathrm{wg}})^2$, which reaches unity only when $\gamma_e=\Gamma_{\mathrm{wg}}$. Under this condition, the right-propagating field radiated by the atom destructively interferes with the directly transmitted field, yielding $R_L=T_L=0$ and $A_L=1$ for left incidence, with the entire incident flux dissipated into non-waveguide modes through atomic decay. Together with perfect transmission for right incidence, this yields perfect nonreciprocal transmission, corresponding to $\Delta R_1=0$, $\Delta T_1=-1$, and $\Delta A_1=1$, as illustrated by the curves labeled with subscript 1 in Figs.~\figpanel{FIG3}{a} and \figpanel{FIG3}{b}. This mechanism agrees with that in Ref.~\cite{chen2022giant}, where nonreciprocal transmission arises from the combined effects of the coupling phase and atomic decay into non-waveguide modes.

At $\mathcal{I}=0$, all hopping links in the central region vanish. Resonators $0$ and $c$ become the terminal resonators of the left and right waveguides, respectively, while the remaining central resonators are isolated and do not participate in scattering. The two waveguides are connected only through the atom, so two-path interference between direct waveguide propagation and atom-mediated propagation is absent. The additional coupling phase $\varphi$ can be removed by a global phase redefinition of the right-waveguide field and thus does not affect the scattering probabilities. Therefore, the scattering probabilities for $(\ell_L,\ell_C,\ell_R)=(1,2,2)$ coincide with those for $(\ell_L,\ell_C,\ell_R)=(1,1,2)$ at $\mathcal{I}=0$ in Sec.~\ref{section3}. At resonance, $\Delta=0$, the left atomic coupling site on resonator $-1$ lies at a standing-wave node, preventing a left-incident photon from exciting the atom and giving $R_L=1$ and $T_L=A_L=0$. The right atomic coupling site on resonator $4$ lies at a standing-wave antinode. Under the dissipation-matching condition $\gamma_e=2g^2/\xi$, right incidence gives $R_R=T_R=0$ and $A_R=1$. The system thus exhibits perfectly asymmetric reflection, corresponding to $\Delta R_2=1$, $\Delta T_2=0$, and $\Delta A_2=-1$, as illustrated by the curves labeled with subscript 2 in Figs.~\figpanel{FIG3}{a} and \figpanel{FIG3}{b}.

\begin{figure}[htbp]
    \centering
    \includegraphics[width=1\linewidth]{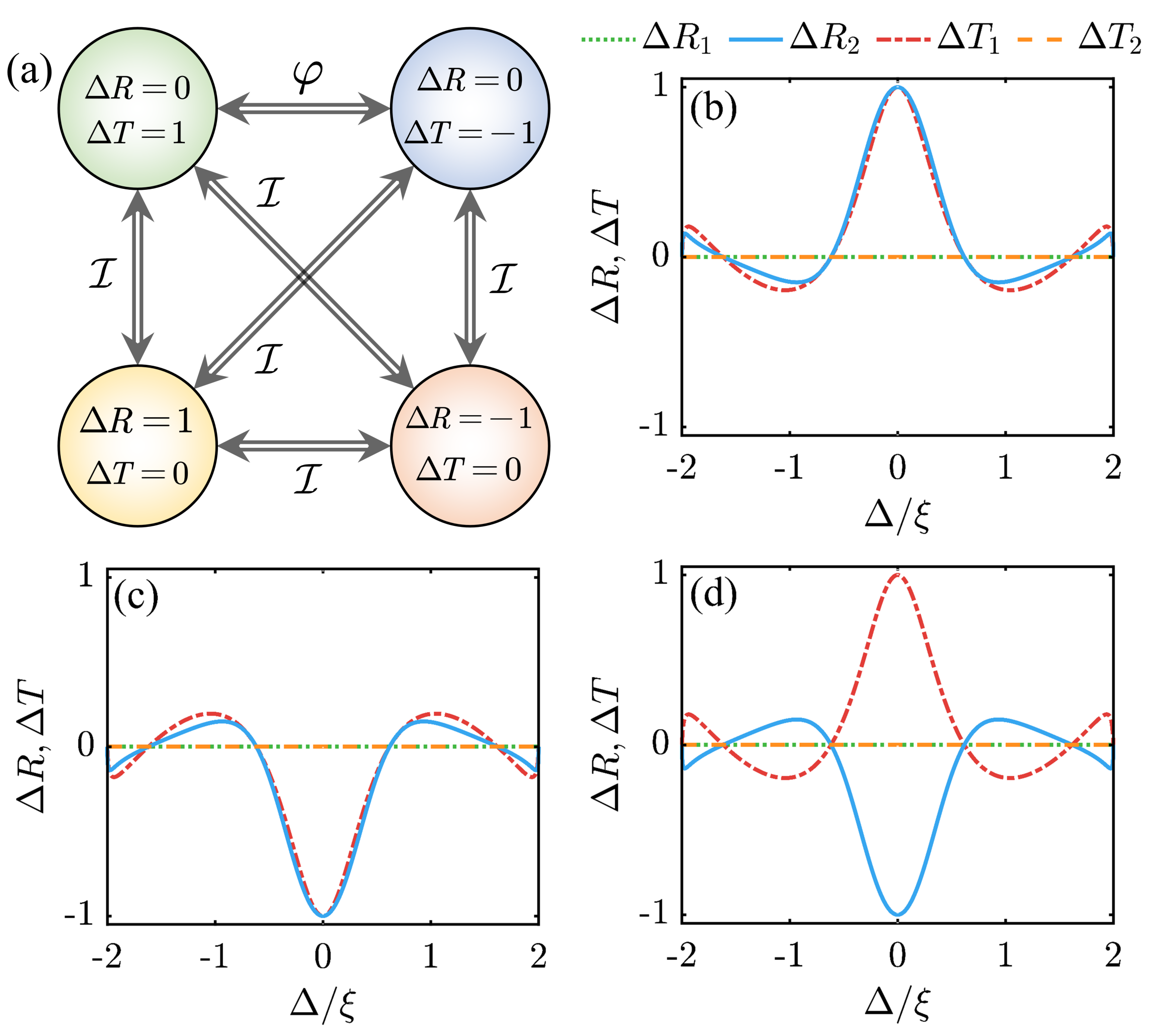}
     \caption{(a) Schematic of four ideal scattering states and the switching between them at resonance, $\Delta=0$. The labels $\varphi$ and $\mathcal{I}$ beside the arrows indicate the corresponding switching parameters. (b)--(d) Differences in reflectance $\Delta R=R_L-R_R$ and transmittance $\Delta T=T_L-T_R$ as functions of the normalized detuning $\Delta/\xi$. In (b)--(d), subscripts $1$ and $2$ correspond to $\mathcal{I}=1$ and $\mathcal{I}=0$, respectively. The segment lengths are $(\ell_L,\ell_C,\ell_R)=(1,2,2)$ in (b) and $(2,2,1)$ in (c) and (d). The coupling phase is $\varphi=-\pi/2$ in (b) and (d), and $\varphi=\pi/2$ in (c). Other parameters are $\omega_e=\omega_c$, $g=\xi/2$, and $\gamma_e=2g^2/\xi$.}
    \label{FIG4}
\end{figure}

Figures~\figpanel{FIG3}{c} and \figpanel{FIG3}{d} show $\Delta R$ and $\Delta T$, respectively, as functions of the normalized detuning $\Delta/\xi$ and the hopping ratio $\mathcal{I}$. As $\mathcal{I}$ decreases from unity, the frequency band with pronounced nonreciprocal transmission near resonance narrows, while asymmetric reflection on either side of resonance becomes stronger and the corresponding bands move toward the center. At $\mathcal{I}=0$, nonreciprocal transmission vanishes, and the two asymmetric reflection bands merge into a broader band centered at resonance. At resonance, $(\Delta R,\Delta T)=(0,-1)$ for any $\mathcal{I}>0$, whereas $(\Delta R,\Delta T)=(1,0)$ at $\mathcal{I}=0$. This switching occurs at the strictly disconnected point, which is distinct from the limit $\mathcal{I}\to0^+$.

The switching from perfect nonreciprocal transmission to perfectly asymmetric reflection described above corresponds to the transition between the upper right and lower left states in Fig.~\figpanel{FIG4}{a}, with $(\Delta R,\Delta T)$ changing from $(0,-1)$ to $(1,0)$. For different choices of the coupling phase $\varphi$ or side-segment lengths $(\ell_L,\ell_R)$, tuning $\mathcal{I}$ from unity to zero enables the other three transitions shown in Figs.~\figpanel{FIG4}{b}--\figpanel{FIG4}{d}, namely $(0,1)\to(1,0)$, $(0,-1)\to(-1,0)$, and $(0,1)\to(-1,0)$, respectively. Thus, under the corresponding parameter configurations, tuning $\mathcal{I}$ enables all four transitions between the two oppositely directed states of perfect nonreciprocal transmission and the two oppositely directed states of perfectly asymmetric reflection. For the geometry considered in Sec.~\ref{section3}, tuning $\mathcal{I}$ interchanges the two perfectly asymmetric reflection states $(1,0)$ and $(-1,0)$ shown at the bottom of Fig.~\figpanel{FIG4}{a}. The two perfect nonreciprocal transmission states $(0,1)$ and $(0,-1)$ at the top can be interchanged by tuning $\varphi$~\cite{chen2022giant}.

\section{Multiple schemes for multistage switching}
\label{section5}

In this section, we examine the effect of the hopping ratio $\mathcal{I}=J/\xi$ on single-photon scattering when the atomic and resonator frequencies differ. The segment lengths are chosen as $(\ell_L,\ell_C,\ell_R)=(3,3,4)$, with $\varphi=\pi/2$, $\omega_c=2\xi$, and $g=\xi/2$. The atomic frequency is $\omega_e=(2-\sqrt{2})\xi$, and the decay rate is $\gamma_e=2\sqrt{2}g^2/\xi$. Although the atomic and resonator frequencies differ, the incident photon is resonant with the atom at $k=\pi/4$, giving $\Delta=0$.

At $\mathcal{I}=0$, all hopping links in the central region vanish, and resonators $0$ and $3$ become the terminal resonators of the left and right waveguides, respectively. For a photon incident from the left, a standing-wave node forms at the atomic coupling site on resonator $-3$, giving $u_{-3}^{(L)}=0$. The boundary condition $u_{-3}^{(L)}=e^{-3i\pi/4}+r_Le^{3i\pi/4}$ then yields $R_L=1$. This node suppresses atomic excitation, eliminating both atom-mediated transmission to the right and non-waveguide loss, so $T_L=A_L=0$.

\begin{figure}[htbp]
    \centering
    \includegraphics[width=1\linewidth]{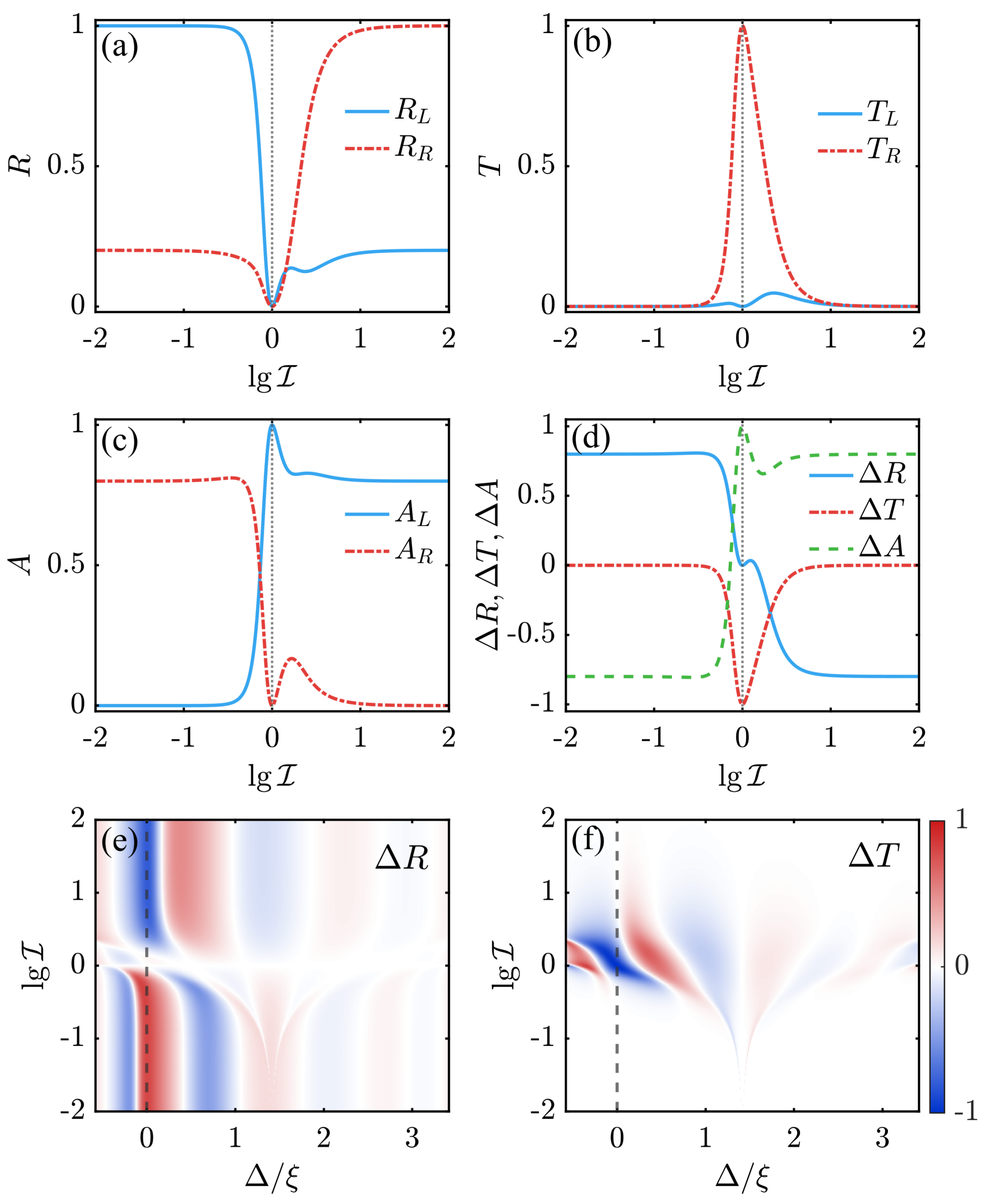}
     \caption{(a) Reflectances $R_L$ and $R_R$, (b) transmittances $T_L$ and $T_R$, and (c) non-waveguide loss probabilities $A_L$ and $A_R$ as functions of $\lg\mathcal{I}$. (d) Differences in reflectance $\Delta R=R_L-R_R$, transmittance $\Delta T=T_L-T_R$, and non-waveguide loss probability $\Delta A=A_L-A_R$ as functions of $\lg\mathcal{I}$. Panels (a)--(d) are evaluated at resonance, $\Delta=0$. (e), (f) $\Delta R$ and $\Delta T$, respectively, as functions of the normalized detuning $\Delta/\xi$ and $\lg\mathcal{I}$. Vertical reference lines mark $\mathcal{I}=1$ in (a)--(d) and $\Delta=0$ in (e) and (f). The segment lengths are $(\ell_L,\ell_C,\ell_R)=(3,3,4)$. Other parameters are $\omega_c=2\xi$, $\omega_e=(2-\sqrt{2})\xi$, $g=\xi/2$, $\gamma_e=2\sqrt{2}g^2/\xi$, and $\varphi=\pi/2$.}
    \label{FIG5}
\end{figure}

For a photon incident from the right, the left coupling site still satisfies $u_{-3}^{(R)}=0$, implying $T_R=0$, whereas the nonzero field at the right coupling site on resonator $7$ allows the incident photon to drive the atom. At $\Delta=0$, $\mathcal G_R=-i\sqrt{2}g$, and Eq.~\eqref{EQ17} gives the atomic excitation amplitude
\begin{equation}
u_e^{(R)}
=
\frac{-i\sqrt{2}g}
{\dfrac{g^2}{\sqrt{2}\xi}
+i\left(\dfrac{\gamma_e}{2}
+\dfrac{g^2}{\sqrt{2}\xi}\right)}.
\label{EQ23}
\end{equation}
Here, the waveguide-induced atomic frequency shift is $\delta\omega=-g^2/(\sqrt{2}\xi)$, and $\Gamma_R=\Gamma_{\mathrm{wg}}=\sqrt{2}g^2/\xi$. Substituting these quantities and the chosen decay rate $\gamma_e=2\sqrt{2}g^2/\xi$ into Eq.~\eqref{EQ18} gives
\begin{equation}
A_R=
\frac{4\gamma_e\Gamma_{\mathrm{wg}}}
{4(\delta\omega)^2+(\gamma_e+\Gamma_{\mathrm{wg}})^2}.
\label{EQ24}
\end{equation}
Since $T_R=0$, this expression and flux conservation give $R_R=0.2$ and $A_R=0.8$. Waveguide truncation introduces a frequency shift and modifies the effective radiative decay rate, so the dissipation-matching condition chosen for the uniform waveguide no longer guarantees complete photon loss. Thus, at $\mathcal{I}=0$, the system exhibits pronounced asymmetric reflection, with perfect reflection for left incidence and a loss probability of $80\%$ for right incidence, consistent with the asymptotic behavior as $\mathcal{I}\to0$ in Figs.~\figpanel{FIG5}{a}--\figpanel{FIG5}{c}. The corresponding differences in Fig.~\figpanel{FIG5}{d} are $\Delta R=0.8$, $\Delta T=0$, and $\Delta A=-0.8$.

At $\mathcal{I}=1$, the waveguide becomes uniform and produces no background reflection. At resonance, $\Delta=0$, Eq.~\eqref{EQ16} gives $\mathcal G_L=-\sqrt{2}g(1+i)$ and $\mathcal G_R=0$. For a photon incident from the left, the waveguide-induced atomic frequency shift vanishes, $\delta\omega=0$, and $\Gamma_L=\Gamma_{\mathrm{wg}}=2\sqrt{2}g^2/\xi$. Equation~\eqref{EQ17} then yields $u_e^{(L)}=2\sqrt{2}g(-1+i)/(\gamma_e+\Gamma_{\mathrm{wg}})$. Since the chosen decay rate satisfies $\gamma_e=\Gamma_{\mathrm{wg}}$, Eq.~\eqref{EQ18} gives $A_L=1$, and flux conservation implies $R_L=T_L=0$. For a photon incident from the right, the total atomic drive vanishes. With no background reflection from the uniform waveguide, the photon is directly transmitted, giving $R_R=0$, $T_R=1$, and $A_R=0$. The system thus exhibits perfect nonreciprocal transmission, with complete photon loss into non-waveguide modes for left incidence and perfect transmission for right incidence, as shown in Figs.~\figpanel{FIG5}{a}--\figpanel{FIG5}{c} at $\lg\mathcal{I}=0$. The corresponding differences in Fig.~\figpanel{FIG5}{d} are $\Delta R=0$, $\Delta T=-1$, and $\Delta A=1$.

As $\mathcal{I}\to\infty$, the subsystem formed by the four central resonators has eigenfrequencies $E_n^{(C)}=\omega_c-2J\cos(n\pi/5)$, with $n=1,\ldots,4$. The magnitudes of their frequency shifts from $\omega_c$ increase with $J$, while the propagation band of the external waveguides remains unchanged. Consequently, all central modes lie far outside this band in the strong-coupling limit, suppressing propagation through the central region. Resonators $-1$ and $4$ then become the effective terminal resonators of the left and right waveguides, respectively.

For a photon incident from the left, a node forms at the atomic coupling site on resonator $7$ at $k=\pi/4$, giving $u_7^{(L)}=0$. The transmitted-wave boundary condition $u_7^{(L)}=(1-i)t_L/\sqrt{2}$ therefore yields $T_L=0$. The left atomic coupling site on resonator $-3$ is no longer at a node, allowing left incidence to drive the atom. The loss probability $A_L$ has the same expression as Eq.~\eqref{EQ24}. Flux conservation then gives $R_L=0.2$, $T_L=0$, and $A_L=0.8$. For a photon incident from the right, the right atomic coupling site still satisfies $u_7^{(R)}=0$. The boundary condition $u_7^{(R)}=[1+i+(1-i)r_R]/\sqrt{2}$ then gives $R_R=1$. This node suppresses atomic excitation, eliminating both atom-mediated transmission to the left and non-waveguide loss, so $T_R=A_R=0$. The system thus exhibits pronounced asymmetric reflection, with a loss probability of $80\%$ for left incidence and perfect reflection for right incidence, consistent with the asymptotic behavior as $\mathcal{I}\to\infty$ in Figs.~\figpanel{FIG5}{a}--\figpanel{FIG5}{c}. The corresponding differences in Fig.~\figpanel{FIG5}{d} are $\Delta R=-0.8$, $\Delta T=0$, and $\Delta A=0.8$ in this limit.

Continuous tuning of $\mathcal{I}$ drives the system from pronounced asymmetric reflection through perfect nonreciprocal transmission at $\mathcal{I}=1$ to pronounced asymmetric reflection with the reflection direction reversed. Figures~\figpanel{FIG5}{e} and \figpanel{FIG5}{f} show $\Delta R$ and $\Delta T$, respectively, as functions of the normalized detuning $\Delta/\xi$ and $\lg\mathcal{I}$, further illustrating this multistage switching process. The switching among the three scattering regimes is most evident at resonance, $\Delta=0$. Scattering also varies with $\mathcal{I}$ away from resonance, but the resonant scattering characteristics are generally no longer maintained. At fixed $\mathcal{I}$, the repeated oscillations along the detuning axis are associated with the finite separation between the two giant-atom coupling sites. The finite propagation delay makes interference between these sites frequency dependent and can give rise to non-Markovian feedback.

\begin{figure}[htbp]
    \centering
    \includegraphics[width=1\linewidth]{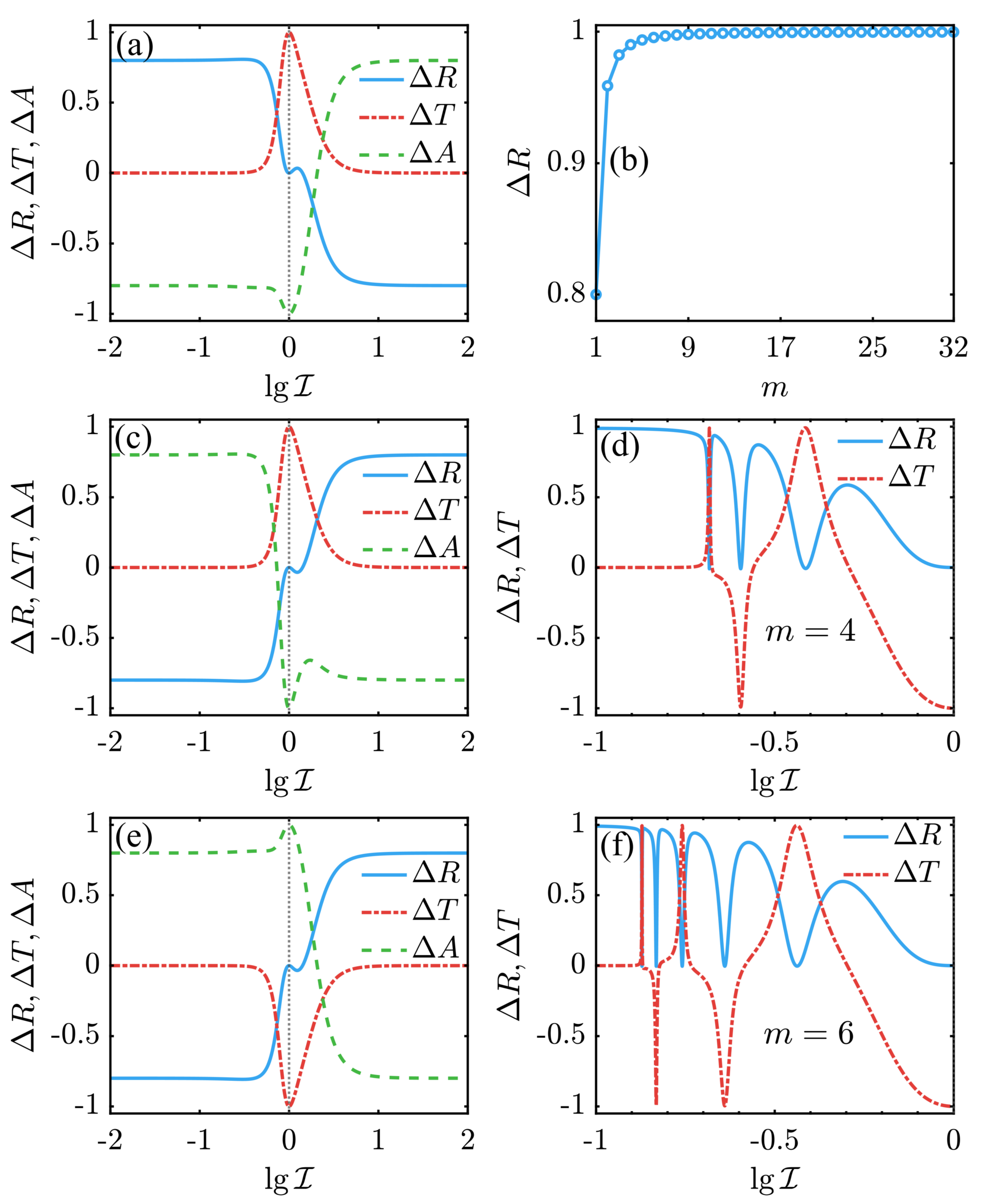}
     \caption{(a), (c), and (e) Differences in reflectance $\Delta R=R_L-R_R$, transmittance $\Delta T=T_L-T_R$, and non-waveguide loss probability $\Delta A=A_L-A_R$ as functions of $\lg\mathcal{I}$. The segment lengths are $(\ell_L,\ell_C,\ell_R)=(3,3,4)$ in (a) and $(4,3,3)$ in (c) and (e). The coupling phase is $\varphi=-\pi/2$ in (a) and (c), and $\varphi=\pi/2$ in (e), with $\omega_e=(2-\sqrt{2})\xi$ and $\gamma_e=2\sqrt{2}g^2/\xi$ in all three panels. Vertical reference lines mark $\mathcal{I}=1$ in (a), (c), and (e). (b) Reflectance difference $\Delta R$ as a function of the positive integer $m$ at $\mathcal{I}=0$. (d), (f) $\Delta R$ and $\Delta T$ as functions of $\lg\mathcal{I}$ for $m=4$ and $m=6$, respectively. Panels (b), (d), and (f) use $(\ell_L,\ell_C,\ell_R)=(4m-1,2m+1,4m)$, $\omega_e=2\xi(1-\mu_m)$, $\gamma_e=2g^2/(\xi\zeta_m)$, and $\varphi=-\pi/2$. All panels are evaluated at resonance, $\Delta=0$. Other parameters are $\omega_c=2\xi$ and $g=\xi/2$.}
    \label{FIG6}
\end{figure}

Figure~\figpanel{FIG5}{d} shows the reference configuration, with $(\ell_L,\ell_C,\ell_R)=(3,3,4)$ and $\varphi=\pi/2$. Changing $\varphi$ to $-\pi/2$ preserves the limiting reflection directions but reverses the nonreciprocal transmission direction at $\mathcal{I}=1$ [Fig.~\figpanel{FIG6}{a}]. At fixed $\varphi=\pi/2$, interchanging the side-segment lengths gives $(\ell_L,\ell_C,\ell_R)=(4,3,3)$. The limiting reflection directions then reverse, whereas the transmission direction at $\mathcal{I}=1$ remains unchanged [Fig.~\figpanel{FIG6}{e}]. The side-segment lengths $(\ell_L,\ell_R)$ determine which atomic coupling site hosts a node at $\mathcal{I}=0$ and as $\mathcal{I}\to\infty$, thereby setting the limiting reflection directions. In contrast, $\varphi$ determines which incident direction decouples from the atom at $\mathcal{I}=1$, setting the direction of perfect nonreciprocal transmission. These directions can therefore be selected independently, yielding the four switching sequences shown in Fig.~\figpanel{FIG5}{d} and Figs.~\figpanel{FIG6}{a}, \figpanel{FIG6}{c}, and \figpanel{FIG6}{e}. For each fixed configuration, continuous tuning of $\mathcal{I}=J/\xi$ connects oppositely directed states of pronounced asymmetric reflection through perfect nonreciprocal transmission.

The preceding analysis extends to more general length configurations. For any positive integer $m$, the segment lengths are chosen as $(\ell_L,\ell_C,\ell_R)=(4m-1,2m+1,4m)$ or the configuration with the side-segment lengths interchanged. The atomic frequency, decay rate, and coupling phase are set to $\omega_e=2\xi(1-\mu_m)$, $\gamma_e=2g^2/(\xi\zeta_m)$, and $\varphi=\pm\pi/2$, respectively, where $\mu_m=\sin[\pi/(4m)]$ and $\zeta_m=\cos[\pi/(4m)]$. These configurations support multistage scattering switching controlled by the hopping ratio $\mathcal{I}=J/\xi$. At $m=1$, the system recovers the basic three-stage switching structure discussed above.

At $\mathcal{I}=1$, the waveguide becomes uniform. At $\Delta=0$, the chosen parameters decouple one incident direction from the atom and simultaneously ensure frequency-shift compensation and dissipation matching. Consequently, $\Delta R=0$ and $\Delta T=(-1)^m\sin\varphi$, yielding perfect nonreciprocal transmission whose direction is determined jointly by the parity of $m$ and the coupling phase.

Figure~\figpanel{FIG6}{b} further shows the reflectance difference $\Delta R$ versus $m$ for the former configuration at $\Delta=0$ and $\mathcal{I}=0$, given by
\begin{equation}
\Delta R
=\frac{4\cos^2\!\left[\pi/(4m)\right]}
{1+3\cos^2\!\left[\pi/(4m)\right]}.
\label{EQ25}
\end{equation}
The corresponding waveguide-induced atomic frequency shift and effective waveguide radiative decay rate are
\begin{equation}
\begin{aligned}
&\delta\omega
=-\frac{g^2}{\xi}\sin\!\left(\frac{\pi}{4m}\right),\\[1mm]
&\Gamma_{\mathrm{wg}}
=\frac{2g^2}{\xi}\cos\!\left(\frac{\pi}{4m}\right),
\end{aligned}
\label{EQ26}
\end{equation}
with $\Gamma_R=\Gamma_{\mathrm{wg}}$. As $m$ increases, $\Delta R$ rises from $0.8$ at $m=1$ to approximately $0.96$ at $m=2$ and ultimately approaches unity. This occurs because the operating point approaches the band center, where the effective detuning tends to zero, $\Delta-\delta\omega\to0$, and the chosen decay rate approaches the effective radiative decay rate in the truncated waveguide, $\Gamma_{\mathrm{wg}}-\gamma_e\to0$. Consequently, $\Delta R\to1$, bringing the system progressively closer to perfectly asymmetric reflection.

Increasing $m$ also introduces additional switching beyond the basic three-stage sequence, leading to repeated alternation between asymmetric reflection predominantly in one direction and nonreciprocal transmission with alternating direction. The segment lengths remain $(\ell_L,\ell_C,\ell_R)=(4m-1,2m+1,4m)$, and the coupling phase is fixed at $\varphi=-\pi/2$. The finite chain formed by the $2m$ internal resonators at $j=1,\ldots,2m$ between sites $0$ and $c$ has eigenenergies
\begin{equation}
E_n^{(C)}
=\omega_c-2J\cos\!\left(\frac{n\pi}{2m+1}\right),
\qquad n=1,\ldots,2m.
\label{EQ27}
\end{equation}
At resonance, $\Delta=0$, the incident photon energy is $E=\omega_c-2\xi\mu_m$. When $E=E_n^{(\mathrm{int})}$, the reflectances for left and right incidence are equal, as in the uniform-waveguide case. The corresponding nonreciprocal transmission operating points within $0<\mathcal{I}<1$ are
\begin{equation}
\mathcal{I}_{\Delta T,n}
=\frac{\mu_m}{\cos[n\pi/(2m+1)]},
\qquad n=1,\ldots,m-1.
\label{EQ28}
\end{equation}
At these points, $\Delta R=0$ and $\Delta T=(-1)^{n+1}\zeta_m$. The direction of nonreciprocal transmission therefore reverses between successive operating points. For finite $m$, these points satisfy $|\Delta T|<1$ and do not yield strictly perfect nonreciprocal transmission. As $m$ increases, the transmittance difference approaches the ideal limits, $\Delta T\to\pm1$.

The reversals in nonreciprocal transmission are accompanied by asymmetric reflection states. For the chosen lengths and resonant incident energy, the effective coefficients in Eq.~\eqref{EQ13} satisfy $\Lambda=-\xi\beta_C/\alpha_C$. Substituting this relation into Eq.~\eqref{EQ12}, setting $\Delta=0$, and multiplying the numerator and denominator by $\alpha_C$ gives the transmittances
\begin{equation}
T_{L,R}
=v_k^2
\left|
\frac{
-i\xi\beta_C\dfrac{\gamma_e}{2}
+g^2\alpha_Ce^{\pm i\varphi}
}{
\alpha_C\left(
i\dfrac{\gamma_e}{2}\mathcal B
+g^2\mathcal S_{\varphi}
\right)
}
\right|^2,
\label{EQ29}
\end{equation}
where the upper and lower signs correspond to left and right incidence, respectively. Taking the continuous limit at $\alpha_C=0$ yields $T_L=T_R$, and hence $\Delta T=0$. The expression for $\alpha_C$ in Eq.~\eqref{EQ11} gives $q=n\pi/(2m)$. Together with $\cos q=\mu_m/\mathcal{I}$, this yields the asymmetric reflection operating points
\begin{equation}
\mathcal{I}_{\Delta R,n}
=\frac{\mu_m}{\cos[n\pi/(2m)]},
\qquad n=1,\ldots,m-1.
\label{EQ30}
\end{equation}
At these points, the transmittance  and reflectance differences are
\begin{equation}
\begin{aligned}
\Delta T&=0,\\[1mm]
\Delta R&=
\frac{
4\zeta_m^2\left(1-\mathcal{I}_{\Delta R,n}^{\,4}\right)
}{
4\zeta_m^2\left(1+\mathcal{I}_{\Delta R,n}^{\,2}\right)^2
+\mu_m^2\left(1-\mathcal{I}_{\Delta R,n}^{\,2}\right)^2
}.
\end{aligned}
\label{EQ31}
\end{equation}
Since $0<\mathcal{I}_{\Delta R,n}<1$, all these operating points satisfy $\Delta R>0$, corresponding to asymmetric reflection in the same direction.

The asymmetric reflection operating points are interleaved with the nonreciprocal transmission points of alternating direction. Increasing $\mathcal{I}$ therefore produces repeated switching between the two scattering functions. Figures~\figpanel{FIG6}{d} and \figpanel{FIG6}{f}, together with the expressions for the two sets of operating points, show that increasing $m$ from $4$ to $6$ raises the number of additional operating points of each type from three to five within the plotted parameter range. This increases the number of transitions between scattering functions within the same interval of the hopping ratio.

\section{Conclusions}
\label{section6}

We have identified complementary mechanisms for controlling directional single-photon scattering in a two-level giant atom coupled at two sites to a nonuniform coupled-resonator waveguide. Nonuniform hopping and asymmetric coupling positions break spatial inversion symmetry and, together with atomic decay into non-waveguide modes, enable perfectly asymmetric reflection under suitable conditions. Its direction is governed by standing-wave nodes at the atomic coupling sites. A nontrivial coupling phase breaks the time-reversal symmetry of the coherent Hamiltonian and produces directional interference in the atomic drive. Decoupling one incident channel, together with frequency-shift compensation and dissipation matching, yields perfect nonreciprocal transmission. The segment lengths and coupling phase thus provide independent selection of the reflection and transmission directions.

The hopping ratio $\mathcal{I}=J/\xi$ controls directional reversal and switching between these scattering functions. With suitable atom--resonator detuning and geometry, its continuous tuning produces multistage switching within a fixed configuration. Increasing the segment lengths along the constructed parameter family brings the limiting reflection contrast toward unity. The discrete-mode response of the central segment also introduces additional transmission windows with alternating direction, interleaved with asymmetric reflection predominantly in one direction. These results show how waveguide engineering and giant-atom interference can extend directional scattering into reconfigurable operation controlled by a single parameter. The proposed mechanism offers a theoretical route to multifunctional single-photon devices and control of directional transport and reflected-light feedback in on-chip quantum networks.

\section*{Acknowledgments}

This work is supported by the National Natural Science Foundation of China  (Grants No. 12564047, No. 11874004, No. 11204019, and No. 12564048).

\bibliography{GA_ref.bib}
\end{document}